\pdfoutput=1
\PassOptionsToPackage{table}{xcolor}
\documentclass[sigconf]{acmart}
\setkeys{acmart.cls}{balance=false}
\usepackage{graphicx}
\usepackage{amsmath}
\usepackage{subcaption}
\usepackage{booktabs}
\usepackage{tabularx}
\usepackage{longtable}
\usepackage{rotating}
\usepackage{array}
\usepackage{makecell}
\usepackage{multirow}
\usepackage{threeparttable}
\usepackage{placeins}
\usepackage{float}
\usepackage{stfloats}
\usepackage{xspace}
\usepackage{xcolor}
\usepackage[most]{tcolorbox}
\usepackage{microtype}
\usepackage{url}
\definecolor{aframe}{RGB}{144,188,232}
\definecolor{aback}{RGB}{248,248,248}
\definecolor{cibg}{RGB}{242,242,242}
\definecolor{cifg}{RGB}{90,90,90}
\definecolor{bestrow}{HTML}{E4E5E4}
\definecolor{gainblue}{HTML}{EEF3F9}
\newtcolorbox{questionbox}[1][]{
enhanced,
colback=aback,
colframe=aframe,
boxrule=1.1pt,
arc=3mm,
left=4mm,
right=4mm,
top=2.5mm,
bottom=2.5mm,
boxsep=0mm,
width=\linewidth,
center,
#1
}

\newtcbox{\cibadge}{on line,
colback=cibg,
colframe=cibg,
boxrule=0pt,
arc=2pt,
left=2pt,right=2pt,top=1pt,bottom=1pt,
boxsep=0pt
}

\copyrightyear{2027}
\acmYear{2027}
\setcopyright{cc}
\setcctype{by}
\acmConference[KDD '27]{Proceedings of the 33rd ACM SIGKDD Conference on Knowledge Discovery and Data Mining V.1}{August 01--05, 2027}{San Jose, CA, USA}
\acmBooktitle{Proceedings of the 33rd ACM SIGKDD Conference on Knowledge Discovery and Data Mining V.1 (KDD '27), August 01--05, 2027, San Jose, CA, USA}
\acmDOI{10.1145/3862868.3871643}
\acmISBN{979-8-4007-3134-1/2027/08}
\newcommand{\method}{PPG-WS\xspace}

\newcommand{\mimic}{MIMIC-III\xspace}
\newcommand{\mcmed}{MC-MED\xspace}

\newcommand{\deltam}{\Delta}
\newcolumntype{Y}{>{\raggedright\arraybackslash}X}
\newcommand{\msd}[2]{\ensuremath{#1_{\pm #2}}}
\newcommand{\bestmsd}[2]{\ensuremath{\mathbf{#1}_{\mathbf{\pm #2}}}}

\newcommand{\KDDLastLineControl}{
  \setlength{\parfillskip}{0pt plus 0.36\columnwidth}%
  \clubpenalty=10000
  \widowpenalty=10000
  \displaywidowpenalty=10000
  \finalhyphendemerits=5000
}

\makeatletter
\newcommand{\daggerauthornote}[1]{%
  \authornotemark[2]
  \g@addto@macro\@authornotes{
    \setcounter{footnote}{2}
    \footnotetext{#1}}
}
\makeatother

\begin{document}
\title[One Signal for All]{One Signal for All: Repurposing Photoplethysmography for Disease Risk Assessment Across the Clinical Spectrum}

\author{Jiaming Liu}
\affiliation{%
  \department{College of Artificial Intelligence}
  \institution{Nanjing University of Aeronautics and Astronautics}
  \city{Nanjing}
  \state{Jiangsu}
  \country{China}
}
\email{gaming@nuaa.edu.cn}
\orcid{0009-0008-0695-5146}

\author{Cheng Ding}
\daggerauthornote{Corresponding author: \nolinkurl{chengding@nuaa.edu.cn}}
\affiliation{%
  \department{Jinling Clinical Medical College, College of Artificial Intelligence}
  \institution{Nanjing University of Aeronautics and Astronautics}
  \city{Nanjing}
  \state{Jiangsu}
  \country{China}
}
\email{chengding@nuaa.edu.cn}
\orcid{0000-0001-8641-9299}

\author{Jian Wu}
\affiliation{%
  \department{College of Computer Science and Technology, State Key Laboratory of Transvascular Implantation Devices}
  \institution{Zhejiang University}
  \city{Hangzhou}
  \state{Zhejiang}
  \country{China}
}
\email{wujian2000@zju.edu.cn}
\orcid{0000-0002-3230-6392}

\author{Hongxia Xu}
\affiliation{%
  \department{State Key Laboratory of Transvascular Implantation Devices}
  \institution{Zhejiang University}
  \city{Hangzhou}
  \state{Zhejiang}
  \country{China}
}
\email{einstein@zju.edu.cn}
\orcid{0000-0001-5384-4627}

\author{Yingli Zuo}
\affiliation{%
  \department{College of Artificial Intelligence}
  \institution{Nanjing University of Aeronautics and Astronautics}
  \city{Nanjing}
  \state{Jiangsu}
  \country{China}
}
\email{yinglizuo@nuaa.edu.cn}
\orcid{0000-0002-7070-1457}

\author{Daoqiang Zhang}
\affiliation{%
  \department{College of Artificial Intelligence}
  \institution{Nanjing University of Aeronautics and Astronautics}
  \city{Nanjing}
  \state{Jiangsu}
  \country{China}
}
\email{dqzhang@nuaa.edu.cn}
\orcid{0000-0002-5658-7643}

\renewcommand{\shortauthors}{Jiaming Liu et al.}

\begin{abstract}
Photoplethysmography (PPG) is routinely and passively acquired during clinical monitoring, yet its clinical use remains largely limited to derived endpoints such as heart rate, oxygen saturation, respiratory rate, and atrial fibrillation detection. We argue that PPG morphology and its hemodynamic content carry far more physiological information than these endpoints exploit. In this study, we traverse the full spectrum of ICD coded diagnoses and pair each with concurrently recorded PPG. For acute conditions, we formulate an early warning task after three hours of observation together with prognosis status prediction; for chronic conditions, we perform classification at the patient level with strict separation by patient. A total of 63 conditions exhibit associations with PPG morphology across eight disease families: cardiovascular, respiratory, infection, renal, metabolic, neurological, gastrointestinal, and hematologic. These findings extend the potential scope of PPG beyond its conventional cardiopulmonary applications. Compared with structured electronic health record models developed within each dataset, PPG models show competitive performance across clinical tasks, with gains varying by target and metric. The improvement is not the central point. Rather, an inexpensive and continuously acquired signal carries physiological evidence across organ systems that current practice rarely examines, positioning PPG not as another predictor for one disease but as a reusable and continuously available view of systemic physiological state.
\end{abstract}

\ccsdesc[500]{Applied computing~Health informatics}
\ccsdesc[300]{Computing methodologies~Neural networks}

\keywords{PPG, clinical time series, prediction across diseases, physiological morphology, external validation}

\maketitle

\newcommand\kddavailabilityurl{https://doi.org/10.5281/zenodo.25421960}
\ifdefempty{\kddavailabilityurl}{}{%
\begingroup\small\noindent\raggedright
\textbf{Resource Availability:}\\
The source code is available at\\
\url{\kddavailabilityurl}\\
and \url{https://github.com/6jm233333/PPG-WS}.\par
\endgroup
}

\KDDLastLineControl

\section{Introduction}

\par Photoplethysmography (PPG) is among the most widely acquired physiological signals in clinical monitoring and is recorded continuously and noninvasively by pulse oximeters, bedside monitors, and wearable devices \cite{allen2007ppg,alian2014ppg}. In routine practice, however, PPG remains largely limited to derived measures, principally heart rate and oxygen saturation, with recent extensions to respiratory rate estimation and atrial fibrillation detection \cite{pimentel2017rr,shen2019ppgaf}. This narrow use does not reflect the
physiological content of the waveform. PPG morphology (pulse waveform shape) is jointly influenced by cardiac timing and ejection, peripheral perfusion (blood supply to peripheral tissues), vascular tone (vessel constriction), respiratory modulation, autonomic activity, and changes in blood flow and pressure across successive beats \cite{allen2007ppg,alian2014ppg}. Prior studies have typically examined PPG within a single prediction target or sensing context, including blood pressure estimation, acute deterioration prediction, cardiovascular screening, and representation pretraining \cite{elgendi2024ppgbp,ming2024dengue,ding2026cardioppg,pillai2025papagei}.
It therefore remains unclear whether routine PPG morphology can serve as a reusable clinical measurement across diseases and prediction tasks.

\par This knowledge gap is clinically important because pathological processes often extend beyond individual organ systems. Cardiovascular and respiratory disorders can
directly alter pulse formation, but infection, renal dysfunction,
electrolyte disturbance, hepatic disease, neurological injury, and
hematologic abnormalities can also perturb circulation, autonomic
regulation, and tissue perfusion. These systemic effects may therefore produce subtle but measurable alterations in pulse morphology, even when PPG is not conventionally used to identify the underlying condition. We therefore investigate whether routinely acquired PPG morphology contains disease associated information across diverse clinical families and prediction tasks, and whether this information provides value beyond that available from structured clinical data.

\begin{figure*}[t]
  \centering
  \includegraphics[width=\textwidth]{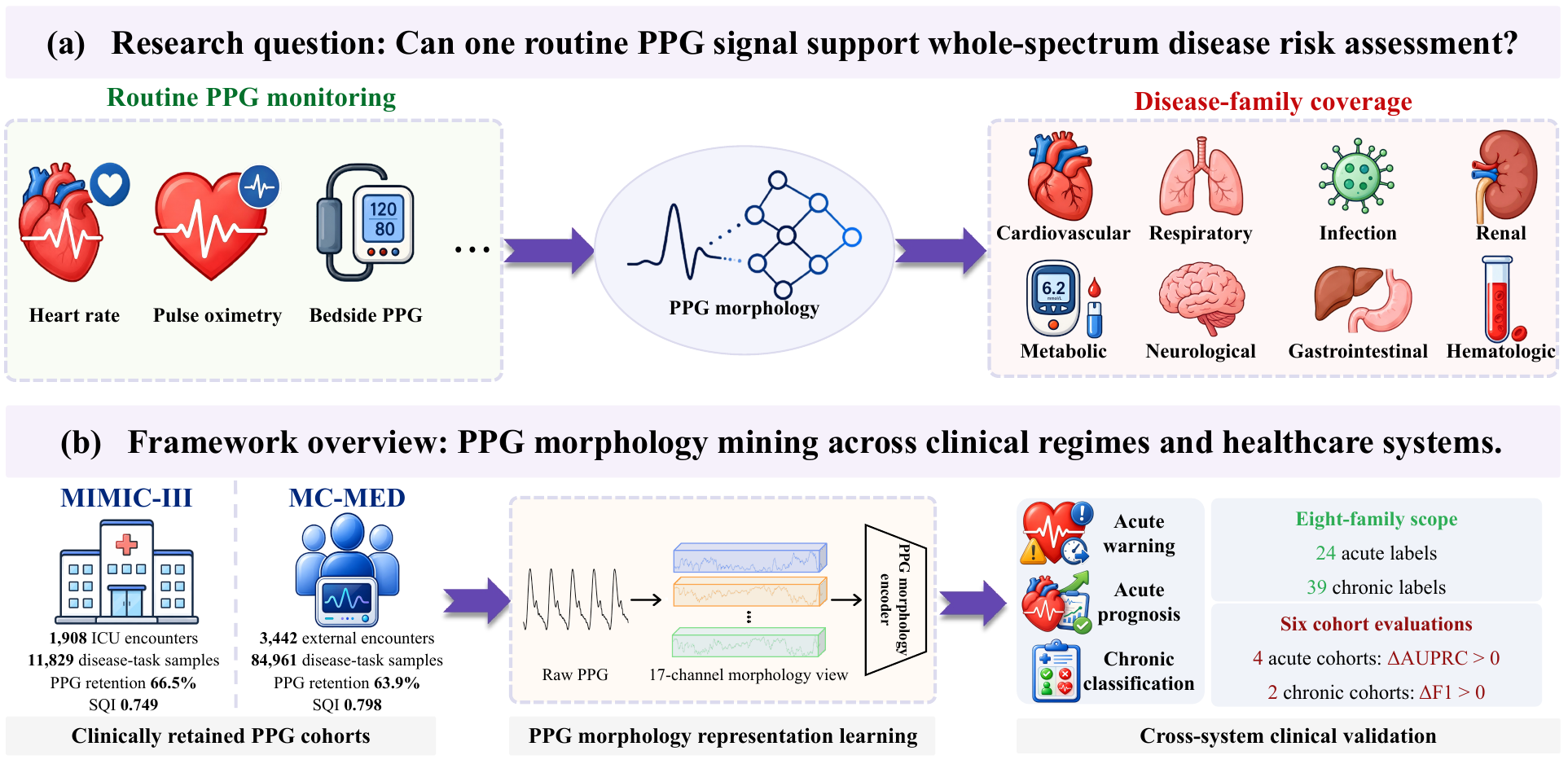}
  \caption{Overview of the study rationale and evaluation across systems.
(a) Routine PPG morphology is examined for information associated with
disease across eight clinical families. (b) A fixed representation with 17
channels and one-dimensional residual network (ResNet1D) predictors fitted separately for each condition are
developed on MIMIC-III and transferred without adaptation to MC-MED across
acute warning, acute prognosis, and chronic/status classification.}
  \Description{The figure presents the study rationale and evaluation
  framework across systems for routine PPG morphology. Panel (a) illustrates
  the mapping from routine PPG monitoring to assessment based on morphology
  across eight clinical families. Panel (b) shows the MIMIC-III and MC-MED
  cohorts, the fixed morphology representation with 17 channels, ResNet1D
  predictors fitted separately for each condition, and evaluation across
  acute warning, acute prognosis, and chronic/status classification.}
  \label{fig:framework}
\end{figure*}

\par To test this hypothesis, the proposed whole-spectrum PPG framework (\method) systematically pairs coded clinical conditions with concurrently recorded PPG using two resources that link clinical records and waveforms across distinct care settings. The \mimic Clinical Database and its matched intensive care unit (ICU) waveform subset are used for model development and internal evaluation, whereas \mcmed v1.0.1 is reserved for frozen external evaluation in an adult emergency department population \cite{johnson2016mimiciii,moody2020mimic3waveformmatched,kansal2025mcmed}. Table~\ref{tab:cohort} reports the resulting analytic cohorts. Each eligible recording is mapped to a fixed 17 channel morphology representation that captures pulse timing, amplitude, derivative landmarks, variability over short intervals, and changes relative to a patient reference. The same representation and ResNet1D architecture are
used throughout, while learned parameters and operating thresholds remain
specific to each condition. We evaluate three clinically distinct regimes: acute warning based on the first three hours of each encounter, acute prognosis after the same observation period, and chronic/status classification at the encounter level. These regimes cover
24 acute and 39 disjoint chronic/status labels. Because each of the 24 acute labels is evaluated in both acute regimes, the study comprises 63 distinct conditions and 87 combinations of conditions and prediction tasks.

\par Across 63 conditions spanning eight clinical families, PPG morphology contains disease associated information beyond conventional cardiopulmonary applications, although its predictive performance varies substantially across conditions and healthcare systems.
Compared with matched EHR references, PPG shows positive acute differences in AUPRC across all four dataset--task summaries and positive chronic/status differences in F1 score in both datasets. These results further indicate that ranking performance transfers more consistently than decision thresholds determined from the source data. The central finding is that an inexpensive, routinely acquired monitoring signal contains reusable physiological information across organ systems.

\section{Related Work}

\par Clinical machine learning increasingly seeks reusable representations
through self supervision, multimodal fusion, and multitask learning.
Temporal self supervision improves clinical time series classification
\cite{yehuda2023selfsupervised}, while multimodal methods address missing
sources and task dependent information needs
\cite{zhang2022m3care,yang2023transformehr,xu2024flexcare}. Most reuse a
learned EHR representation for predefined tasks within one data ecosystem.
We instead ask whether one routinely acquired physiological measurement with
fixed, clearly defined semantics remains informative as disease identity, temporal
target, and healthcare system change. Accordingly, \method uses a fixed measurement definition and architecture while fitting a separate predictor for each condition.

\par Biosignal models increasingly span datasets and endpoints. The Biosignal
Transformer (BIOT) unifies heterogeneous electroencephalography (EEG),
electrocardiography (ECG), and sensory inputs \cite{yang2023biot}; Medformer
models multiscale channel structure \cite{wang2024medformer}; and PaPaGei
pretrains morphology aware PPG representations for diverse health tasks
\cite{pillai2025papagei}. Disease specific studies also use PPG for acute
deterioration and cardiovascular screening
\cite{ming2024dengue,ding2026cardioppg}. PaPaGei tests transfer of a learned
encoder, whereas our study tests the information content of an explicit
17 channel morphology space across warning, prognosis, and a disjoint
chronic/status label set. These questions are complementary.

\par PPG characteristics vary across acquisition protocols, sensors, sites, populations, perfusion states, and levels of signal quality \cite{elgendi2024ppgbp,orphanidou2015sqi}. Such shifts may preserve ranking while altering calibration and the performance of thresholds selected from source data; moreover, AUPRC depends on prevalence \cite{mcdermott2024aurocauprc,saito2015pr}. Prior studies commonly retrain or adapt models, or conduct probing analyses, within each target dataset \cite{yang2023biot,wang2024medformer,pillai2025papagei,gong2017crossEHR}. Our frozen external evaluation, matched EHR references, morphology ablations, and quality controls assess whether physiological information persists across healthcare systems.

\section{Study Design}
\label{sec:method}

\subsection{Data Sources and Cohort Construction}
\label{sec:problem}

\par The MIMIC-III Clinical Database contains deidentified critical care
records collected at Beth Israel Deaconess Medical Center between 2001 and
2012 \cite{johnson2016mimiciii}. Adult admissions are linked to the
MIMIC-III Waveform Database Matched Subset, which comprises 22,317 waveform
records from 10,282 patients
\cite{moody2020mimic3waveformmatched}. MIMIC-III provides the development
data for cohort construction, model training, validation based selection of
model states and operating thresholds, and internal testing. Only encounters
that meet the clinical, temporal, and waveform eligibility criteria specified
for each task are included in the analytic cohorts reported in
Table~\ref{tab:cohort}.

\par MC-MED v1.0.1 comprises multimodal records for 118,385 adult emergency
department visits involving 70,545 patients treated at Stanford Health Care
between 2020 and 2022 \cite{kansal2025mcmed}. Unlike the intensive care
setting represented by MIMIC-III, MC-MED reflects monitored emergency care
and includes continuous physiological waveforms and clinical records with
timestamps. MC-MED is reserved for external evaluation of the PPG models.
For these models, preprocessing statistics, score orientations, model states,
and operating thresholds selected using MIMIC-III are applied to MC-MED
without model updating, recalibration, or threshold reselection.

\par Table~\ref{tab:cohort} separates the published scale of each source
resource from the corresponding analytic cohorts used in this study. In both
datasets, an acute analysis row represents an eligible instance defined by
one condition and one encounter. Because the acute warning and prognosis
cohorts are constructed independently using eligibility criteria defined for
each regime, their patient, encounter, and row counts differ even though both
cohorts use the same 24 acute labels. For chronic/status classification, each
analysis row represents a pair consisting of one label and one encounter, but
the denominator is constructed differently in the two datasets. In
MIMIC-III, eligibility criteria defined separately for each label yield 5,595
such pairs from 1,692 encounters across 39 chronic/status labels. In MC-MED,
each of the 2,132 eligible encounters is evaluated against all 39 targets,
yielding \(2{,}132\times39=83{,}148\) pairs of labels and encounters. Each
MC-MED encounter contributes one positive row for the retained index label
and 38 benchmark-negative rows, yielding a 2.6\% positive-row proportion.
The target is the recorded index diagnosis; comorbidity status for the
remaining labels is unascertained. Patients may contribute multiple rows
across conditions, regimes, or labels. Within each \mimic condition--task
evaluation, records from the same patient share one partition.

\begin{table*}[t]
\centering
\caption{Data resources and task-specific analytic cohorts.}
\label{tab:cohort}

\scriptsize
\setlength{\tabcolsep}{2.8pt}
\renewcommand{\arraystretch}{1.08}
\begin{tabular*}{\textwidth}{@{\extracolsep{\fill}}llll@{}}
\toprule
\multicolumn{4}{@{}l}{\textbf{Parent resources}} \\
\textbf{Resource}
& \textbf{Care setting and period}
& \textbf{Published scale}
& \textbf{Role in this study} \\
\midrule
MIMIC-III
\cite{johnson2016mimiciii,moody2020mimic3waveformmatched}
& Adult intensive care, 2001 to 2012
& 22,317 waveform records; 10,282 patients
& Development, internal evaluation, and all selection \\
MC-MED v1.0.1
\cite{kansal2025mcmed}
& Monitored adult emergency care, 2020 to 2022
& 118,385 visits; 70,545 patients
& Frozen external PPG evaluation \\
\end{tabular*}
\vspace{-0.5pt}
\begin{tabular*}{\textwidth}{@{\extracolsep{\fill}}lcccccc@{}}
\midrule
\multicolumn{7}{@{}l}{\textbf{Analytic cohorts}} \\
\textbf{Dataset}
& \textbf{Clinical regime}
& \textbf{Labels}
& \textbf{Patients}
& \textbf{Encounters}
& \textbf{Analysis rows}
& \textbf{Positive rows, $n$ (\%)} \\
\midrule
\multirow{3}{*}{MIMIC-III}
& Acute warning   & 24 & 1,296 & 1,352 & 3,044  & 2,161 (71.0) \\
& Acute prognosis & 24 & 1,325 & 1,383 & 3,190  & 2,308 (72.4) \\
& Chronic/status  & 39 & 1,616 & 1,692 & 5,595  & 3,853 (68.9) \\
\addlinespace[1pt]
\multirow{3}{*}{MC-MED}
& Acute warning   & 24 & 1,188 & 1,260 & 1,260  & 683 (54.2) \\
& Acute prognosis & 24 & 532   & 553   & 553    & 317 (57.3) \\
& Chronic/status  & 39 & 1,907 & 2,132 & 83,148 & 2,132 (2.6) \\
\bottomrule
\end{tabular*}
\end{table*}

\subsection{Clinical Tasks and Label Spaces}
\label{sec:tasks}

\par
\begin{figure}[t]
  \centering
  \includegraphics[width=\columnwidth]{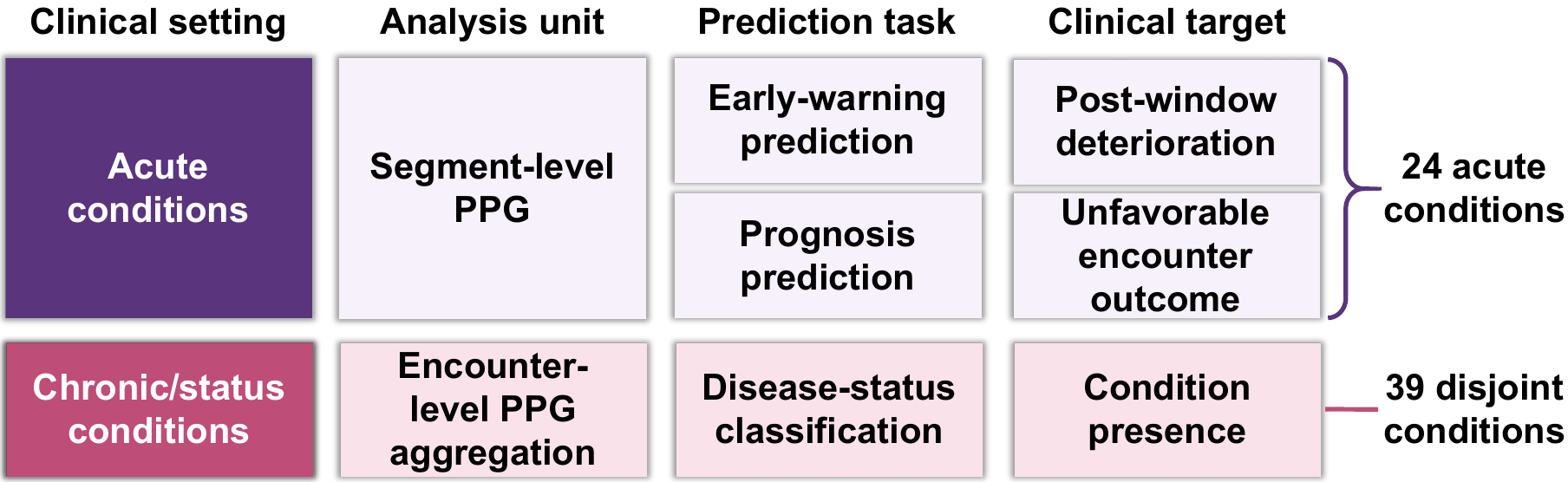}
  \caption{Clinical task formulations and disjoint label spaces across three prediction regimes.}
  \Description{Acute warning and prognosis share 24 labels and an evidence
  window of three hours but use different endpoints and eligibility rules.
  Chronic/status classification uses 39 labels disjoint from the acute
  label space.}
  \label{fig:task_formulation}
\end{figure}

 Figure~\ref{fig:task_formulation} summarizes three clinical regimes developed in \mimic and evaluated without adaptation in \mcmed. Warning and prognosis share 24 acute conditions and a three hour evidence window but differ in their endpoints and eligibility criteria. For encounter $i$, $t_{0,i}$ denotes hospital admission in MIMIC-III or emergency department arrival in MC-MED. We use a three hour observation window to balance early assessment and cohort size:
\begin{equation}
t_{c,i}=t_{0,i}+3\,\mathrm{h},
\qquad
\mathcal{E}_i=[t_{0,i},t_{c,i}].
\label{eq:acute_time_index}
\end{equation}
PPG inputs use evidence within $\mathcal{E}_i$. Events occurring by $t_{c,i}$ do not define positive warning samples; later information is used only to construct targets. The three hour interval therefore defines an observation window rather than an outcome horizon.

\par The warning task estimates post cutoff deterioration risk within each disease cohort. Let $A_i\in{0,1}$ denote an adverse trajectory, $T_i^{\mathrm{event}}$ the earliest valid subsequent event, and $T_i^{\mathrm{censor}}$ the encounter end for an event free trajectory:
\begin{equation}
y_i^{\mathrm{warn}}=
\begin{cases}
1, & A_i=1\ \text{and}\ T_i^{\mathrm{event}}>t_{c,i},\\
0, & A_i=0\ \text{and}\ T_i^{\mathrm{censor}}>t_{c,i}.
\end{cases}
\label{eq:warning_label}
\end{equation}
\par When structured timestamps are unavailable, DeepSeek-V3-250324, run at temperature 0 with a fixed schema and explicit temporal constraints, extracts the earliest clinically supported event time. Records are excluded when event timing is unavailable, ambiguous, flagged for review, or within the observation window; negative encounters ending by the cutoff are also excluded. The task therefore targets subsequent deterioration rather than retrospective diagnosis or inferred disease onset.

\par The prognosis task predicts unfavorable outcomes after the three hour observation window. Positives include death or hospice care, transfer to higher care, prolonged or escalated care without recovery discharge, or hospitalization for at least 14 days; negatives include home discharge or home health services and, in \mcmed, a short low risk observation stay. Structured rules are applied first, followed by deterministic DeepSeek-V3-250324 extraction for unresolved cases; only unflagged favorable or unfavorable labels are retained, and LLM-generated text and embeddings are excluded from predictors. Warning and prognosis have separate eligibility rules. Patient separation applies within each \mimic condition--task evaluation.

\par Chronic/status classification uses 39 one versus rest labels disjoint from the acute set. In MC-MED, each encounter contributes one positive index label and 38 nonindex benchmark negatives for index-diagnosis discrimination. Acute and chronic/status tasks therefore cover distinct label sets. PPG inputs are restricted to the task's evidence window.

\subsection{PPG Morphology Representation}
\label{sec:morphology}

\par Each eligible recording is represented as an ordered sequence of 17 prespecified morphology channels derived from the PPG waveform, its first time derivative (velocity plethysmogram, VPG), and its second time derivative (acceleration plethysmogram, APG). These are derived measurements, not 17 acquisition channels. The channels describe timing, amplitude, derivative landmarks (characteristic peaks and troughs), short interval variability, and changes relative to a within-recording patient reference in the fixed order listed in
Table~\ref{tab:full17_dictionary}. Seven relative channels are computed as $\operatorname{Rel}(z)=(z-z_{\mathrm{ref}})/(\lvert z_{\mathrm{ref}}\rvert+\epsilon)$, where $z_{\mathrm{ref}}$ is the median of the first ten admissible beats in the same recording. The coefficient of variation (CV) summarizes variability relative to the mean and is calculated over ten-beat windows containing at least two valid beats. Both operations use only information from the current recording.

\par $T_{\pi}$ denotes the time between successive pulses, and pulse amplitude
($\mathrm{PA}$) describes pulse height. The systolic index ($\mathrm{SI}$)
summarizes the systolic upstroke, the rising portion of the pulse, whereas
the diastolic slope index (DSI) describes the falling slope after the peak.
The variables $u$ and $v$ denote VPG landmarks, whereas $a$, $b$, and $c$
denote APG landmarks. The patient-relative form of DSI is denoted by
$\mathrm{DSI}_{\mathrm{Rel}}$. For $B_i$ eligible beats, the ordered matrix $\widetilde{\mathbf{X}}_i\in\mathbb{R}^{B_i\times17}$ is resampled to 500 positions along normalized recording time and transposed:
\begin{equation}
\mathbf{X}_i
=
\left[
\mathcal{I}_{500}
\!\left(\widetilde{\mathbf{X}}_i\right)
\right]^{\mathsf{T}}
\in\mathbb{R}^{17\times 500},
\qquad
X_{i,j,t}^{\mathrm{std}}
=
\frac{X_{i,j,t}^{\mathrm{imp}}-\mu_j^{\mathrm{train}}}
{\widetilde{\sigma}_j^{\mathrm{train}}}.
\label{eq:tensor_construction}
\end{equation}
Here, $\widetilde{\sigma}_j^{\mathrm{train}}=\sigma_j^{\mathrm{train}}$ when $\sigma_j^{\mathrm{train}}>10^{-12}$ and equals 1 otherwise. Resampling preserves temporal order while standardizing the morphology sequence to 500 positions. Imputation and scaling statistics are estimated from the \mimic training partition and applied unchanged to validation, internal testing, and \mcmed. Full17 consists of the waveform-derived morphology channels defined above.

\begin{table}[t]
\centering
\caption{Full17 PPG morphology channels in input order and morphological
interpretations. The representation is fixed across MIMIC-III and MC-MED.}
\label{tab:full17_dictionary}
\begin{threeparttable}
\footnotesize
\setlength{\tabcolsep}{2.0pt}
\renewcommand{\arraystretch}{1.2}
\begin{minipage}{0.95\columnwidth}
\centering
\begin{tabularx}{\linewidth}{
@{}
>{\raggedright\arraybackslash}p{0.125\linewidth}
>{\centering\arraybackslash}p{0.145\linewidth}
>{\raggedright\arraybackslash}X
@{}
}
\toprule
\textbf{View}
& \textbf{Feature}
& \textbf{Morphological interpretation} \\
\midrule

Relative
& $T_{\mathrm{sp,Rel}}$
& Displacement of systolic peak timing relative to the patient reference. \\[2pt]

Time
& $T_{\mathrm{sp}}$
& Systolic upstroke duration and timing of peak ejection. \\[2pt]

Time
& $\mathrm{SI}$
& Systolic geometry sensitive to stiffness and transmission. \\[2pt]

Variability
& $\mathrm{CV}_{T_{\pi}}$
& Variability of successive pulse intervals over short intervals. \\[2pt]

Time
& $A_{\mathrm{off}}$
& Terminal pulse morphology and recoil at the end of the beat. \\[2pt]

Relative
& $A_{\mathrm{sp,Rel}}$
& Change in systolic PA relative to the patient reference. \\[2pt]

Relative
& $\mathrm{SI}_{\mathrm{Rel}}$
& Change in geometry sensitive to stiffness relative to the patient reference. \\[2pt]

Time
& $T_{\mathrm{sys}}/T_{\mathrm{dia}}$
& Balance between systole and diastole and timing of wave reflection. \\[2pt]

Derivative
& $T_u/T_{\pi}$
& Timing of rapid ejection in the VPG after normalization by cycle. \\[2pt]

Derivative
& $T_b/T_{\pi}$
& Timing of early deceleration in the APG after normalization by cycle. \\[2pt]

Variability
& $\mathrm{CV}_{\mathrm{PA}}$
& Variability of PA over short intervals. \\[2pt]

Derivative
& $T_v$
& Deceleration after systole and timing of the reflected wave. \\[2pt]

Derivative
& $(T_u-T_a)/T_{\pi}$
& Timing relation between VPG and APG during the systolic upstroke. \\[2pt]

Relative
& $\mathrm{DSI}_{\mathrm{Rel}}$
& Change in the diastolic waveform slope relative to the patient reference. \\[2pt]

Relative
& $T_{c,\mathrm{Rel}}$
& Late systolic derivative morphology relative to the patient reference. \\[2pt]

Relative
& $A_{\mathrm{off,Rel}}$
& Change in terminal PA relative to the patient reference. \\[2pt]

Relative
& $A_{\mathrm{on,Rel}}$
& Change in onset and baseline amplitude relative to the patient reference. \\

\bottomrule
\end{tabularx}
\end{minipage}

\end{threeparttable}
\end{table}

\subsection{Model Training and Evaluation}
\label{sec:resnet_training}

\par For recording $i$ and condition $k$, the morphology tensor
$\mathbf{X}_i\in\mathbb{R}^{17\times500}$ from
Equation~\eqref{eq:tensor_construction} is mapped to a probability estimate:

\begin{equation}
p_{i,k}
=
\sigma\!\left(f_{\theta_k}(\mathbf{X}_i)\right),
\label{eq:primary_model}
\end{equation}

\noindent where $f_{\theta_k}$ is a ResNet1D predictor fitted separately for
condition $k$. The input construction and backbone architecture are fixed
across conditions, whereas model parameters and operating thresholds are
selected separately for each condition. The ResNet1D backbone uses a
residual architecture with 18 layers and receives $\mathbf{X}_i$ with
channels as the leading dimension. It comprises a convolutional stem with
kernel size 7, four residual stages with widths 64, 128, 256, and 512 and
block counts $(2,2,2,2)$, global average pooling, and a linear output head.

\par Class weights are computed using the training partition only. For
condition $k$, let $N_k^{+}$ and $N_k^{-}$ be the positive and negative
training counts, with $N_k=N_k^{+}+N_k^{-}$. Using
$\alpha_k=N_k^{-}/\max(N_k^{+},1)$, the model minimizes

\begin{equation}
\mathcal{L}_k
=
-\frac{1}{N_k}
\sum_{i=1}^{N_k}
\left[
\alpha_k y_{i,k}\log p_{i,k}
+
(1-y_{i,k})\log\!\left(1-p_{i,k}\right)
\right].
\label{eq:weighted_bce}
\end{equation}

Balanced sampling is restricted to training. Models are optimized using
AdamW, with early stopping based on \mimic validation performance. Selected
model states are transferred to \mcmed without further updates. Random seeds
and training configurations are recorded for reproducibility.

\par Model states and operating thresholds are selected separately using
\mimic validation data. For acute tasks, model states maximize validation
AUPRC, whereas condition specific thresholds maximize validation F1, with
sensitivity plus specificity breaking ties. For chronic/status classification,
eight prespecified configurations formed by two seeds, two learning rates,
and two dropout rates are ranked by validation F1, AUPRC, and specificity,
subject to specificity $\geq 0.20$. Score orientation is fixed as the
positive-class probability, rather than selected from validation data.
Selected model states and thresholds are then fixed for the \mimic test set
and \mcmed. We report
AUPRC for ranking and F1 at these thresholds, interpreting AUPRC relative to
label prevalence \cite{mcdermott2024aurocauprc}. Dataset and regime summaries are condition-macro means (equal weight per
condition) with sample standard deviation (SD). Family-balanced macro
summaries give equal weight to the eight family means. F1 and AUPRC are
dimensionless scores on a 0--1 scale; $\Delta$ is an absolute score difference.
Patient-level uncertainty is quantified for five fixed tasks in an
independent \mimic prognosis supplement. We draw 5,000 patient-cluster
bootstrap resamples from the supplement's full 255-patient test pool, sharing
patient weights across tasks and keeping predictions and thresholds fixed.
The 2.5th and 97.5th percentiles of the condition-macro scores across these
five tasks form 95\% confidence intervals.

\subsection{Comparators and Ablations}
\label{sec:comparators_controls}

\par Each PPG task is compared with a dataset-specific structured EHR
reference using matched analysis rows and targets. EHR inputs vary by dataset
and regime. The \mimic chronic/status reference uses admission type,
admission diagnosis, and ICD-derived candidate fields. The \mcmed acute
references use demographics, arrival timing, chief complaint, diagnoses,
and candidate fields, whereas the chronic/status reference uses only
demographics and arrival timing. These covariates come from source clinical
records; LLM-generated text and embeddings are not predictor inputs. Variables and model classes are
informed by disease family literature, but the resulting models serve as
matched analysis references rather than reproductions of previously published
endpoint models. PPG models are developed in \mimic and transferred unchanged
to \mcmed, whereas EHR references are fitted separately within each dataset.
Within each dataset, performance differences are reported as
$\Delta=\mathrm{PPG}-\mathrm{EHR}$.

\par In an independent MIMIC-III cohort, we compared PPG morphology with a bedside-monitor reference on the same patients, splits and test rows. The reference used age, sex and six summaries each of HR, PULSE and SpO$_2$ from the same three-hour window as PPG. To test whether the two scores carried complementary information, we averaged them with a weight selected on validation data (Table~\ref{tab:control}).

\par Full17 is compared with a 10-channel representation without relative
features (NoREL10) and a seven-channel raw-morphology subset (RawOnly7).
Demographic, signal quality, prevalence, and permuted label controls evaluate
whether performance can be explained by information unrelated to morphology.
Shapley additive explanations (SHAP) attributions
\cite{lundberg2017shap} are summarized by clinical regime and disease family
and interpreted as associations rather than causal effects.

\section{Results}
\label{sec:results}

\subsection{Acute Warning and Prognosis}

Table~\ref{tab:acute_family_results} summarizes family level performance for
acute warning and prognosis. PPG yields positive AUPRC differences for warning
and prognosis in \mimic ($+0.115$ and $+0.091$) and \mcmed ($+0.075$ and
$+0.072$), whereas MC-MED warning F1 decreases slightly
($\deltam\mathrm{F1}=-0.014$). This contrast indicates that ranking transfers
more consistently than source selected operating thresholds.

\begin{table*}[t]
\centering
\caption{Acute warning and prognosis performance by disease family in
MIMIC-III and MC-MED. Family rows report unweighted means $\pm$ sample SD
across condition--task pairs within each family; Family macro reports the
unweighted mean $\pm$ sample SD across the eight family means.
$\Delta=\mathrm{PPG}-\mathrm{EHR}$.}
\label{tab:acute_family_results}
\begin{threeparttable}
\footnotesize
\setlength{\tabcolsep}{2.8pt}
\renewcommand{\arraystretch}{1.03}
\begin{tabular*}{\textwidth}{
@{\extracolsep{\fill}}
>{\raggedright\arraybackslash}p{0.255\textwidth}
r
rrr
@{\hspace{7pt}}
rrr
@{}
}
\toprule
\multirow{2}{*}{\textbf{Disease family}}
& \multirow{2}{*}{\textbf{$n$}}
& \multicolumn{3}{c}{\textbf{F1 $\uparrow$}}
& \multicolumn{3}{c}{\textbf{AUPRC $\uparrow$}} \\
\cmidrule(lr){3-5}
\cmidrule(lr){6-8}
& &
\multicolumn{1}{c}{\textbf{EHR}}
& \multicolumn{1}{c}{\textbf{PPG}}
& \multicolumn{1}{c}{\textbf{$\Delta$}}
& \multicolumn{1}{c}{\textbf{EHR}}
& \multicolumn{1}{c}{\textbf{PPG}}
& \multicolumn{1}{c}{\textbf{$\Delta$}} \\
\midrule

\multicolumn{8}{@{}l}{\bfseries MIMIC-III: internal comparison} \\[-1pt]
Cardiovascular \cite{tiwari2020af}
& 12 & \msd{0.780}{0.060} & \bestmsd{0.803}{0.079} & $+0.024$
& \msd{0.697}{0.090} & \bestmsd{0.767}{0.097} & $+0.070$ \\
Respiratory \cite{bendavid2022resp}
& 10 & \msd{0.835}{0.136} & \bestmsd{0.869}{0.051} & $+0.034$
& \msd{0.808}{0.104} & \bestmsd{0.832}{0.058} & $+0.024$ \\
Infection \cite{adams2022trews}
& 4 & \bestmsd{0.922}{0.007} & \msd{0.914}{0.025} & $-0.008$
& \msd{0.846}{0.018} & \bestmsd{0.902}{0.046} & $+0.057$ \\
Renal \cite{tomasev2019aki}
& 2 & \bestmsd{0.840}{0.003} & \msd{0.812}{0.005} & $-0.028$
& \bestmsd{0.757}{0.021} & \msd{0.703}{0.038} & $-0.054$ \\
Metabolic \cite{mantena2022hypoglycemia}
& 4 & \msd{0.853}{0.036} & \bestmsd{0.883}{0.041} & $+0.030$
& \msd{0.790}{0.063} & \bestmsd{0.840}{0.065} & $+0.050$ \\
Neurological \cite{klug2024strokeDynamic}
& 4 & \msd{0.793}{0.132} & \bestmsd{0.935}{0.012} & $+0.143$
& \msd{0.873}{0.101} & \bestmsd{0.925}{0.052} & $+0.052$ \\
Gastrointestinal \cite{shung2020ugib}
& 10 & \bestmsd{0.799}{0.098} & \msd{0.793}{0.149} & $-0.007$
& \msd{0.671}{0.132} & \bestmsd{0.778}{0.064} & $+0.107$ \\
Hematologic \cite{zhou2024sic}
& 2 & \bestmsd{0.694}{0.005} & \msd{0.571}{0.010} & $-0.123$
& \bestmsd{0.664}{0.013} & \msd{0.615}{0.049} & $-0.049$ \\
\addlinespace[1.5pt]
\textbf{Family macro}
& NA & \msd{0.814}{0.066} & \bestmsd{0.823}{0.114} & $+0.009$
& \msd{0.763}{0.080} & \bestmsd{0.795}{0.103} & $+0.032$ \\

\midrule
\multicolumn{8}{@{}l}{\bfseries MC-MED: frozen PPG; EHR fitted within the dataset} \\[-1pt]
Cardiovascular \cite{tiwari2020af}
& 12 & \msd{0.630}{0.310} & \bestmsd{0.749}{0.140} & $+0.119$
& \msd{0.622}{0.232} & \bestmsd{0.716}{0.152} & $+0.095$ \\
Respiratory \cite{bendavid2022resp}
& 10 & \bestmsd{0.638}{0.167} & \msd{0.609}{0.263} & $-0.029$
& \msd{0.554}{0.209} & \bestmsd{0.662}{0.237} & $+0.109$ \\
Infection \cite{adams2022trews}
& 4 & \msd{0.733}{0.109} & \bestmsd{0.734}{0.111} & $+0.001$
& \msd{0.637}{0.073} & \bestmsd{0.642}{0.137} & $+0.005$ \\
Renal \cite{tomasev2019aki}
& 2 & \bestmsd{0.728}{0.051} & \msd{0.725}{0.049} & $-0.003$
& \msd{0.611}{0.007} & \bestmsd{0.754}{0.061} & $+0.143$ \\
Metabolic \cite{mantena2022hypoglycemia}
& 4 & \msd{0.710}{0.146} & \bestmsd{0.758}{0.177} & $+0.048$
& \msd{0.616}{0.214} & \bestmsd{0.772}{0.157} & $+0.156$ \\
Neurological \cite{klug2024strokeDynamic}
& 4 & \msd{0.769}{0.072} & \bestmsd{0.778}{0.075} & $+0.009$
& \msd{0.659}{0.129} & \bestmsd{0.811}{0.102} & $+0.152$ \\
Gastrointestinal \cite{shung2020ugib}
& 10 & \bestmsd{0.839}{0.042} & \msd{0.833}{0.031} & $-0.007$
& \bestmsd{0.739}{0.102} & \msd{0.715}{0.046} & $-0.024$ \\
Hematologic \cite{zhou2024sic}
& 2 & \bestmsd{0.710}{0.114} & \msd{0.708}{0.235} & $-0.002$
& \msd{0.661}{0.163} & \bestmsd{0.665}{0.324} & $+0.005$ \\
\addlinespace[1.5pt]
\textbf{Family macro}
& NA & \msd{0.720}{0.067} & \bestmsd{0.737}{0.064} & $+0.017$
& \msd{0.637}{0.053} & \bestmsd{0.717}{0.059} & $+0.080$ \\
\bottomrule
\end{tabular*}
\end{threeparttable}
\end{table*}

\subsection{Disjoint Chronic/Status Classification}

\par
\begin{figure}[t]
  \centering
  \includegraphics[width=\columnwidth]
  {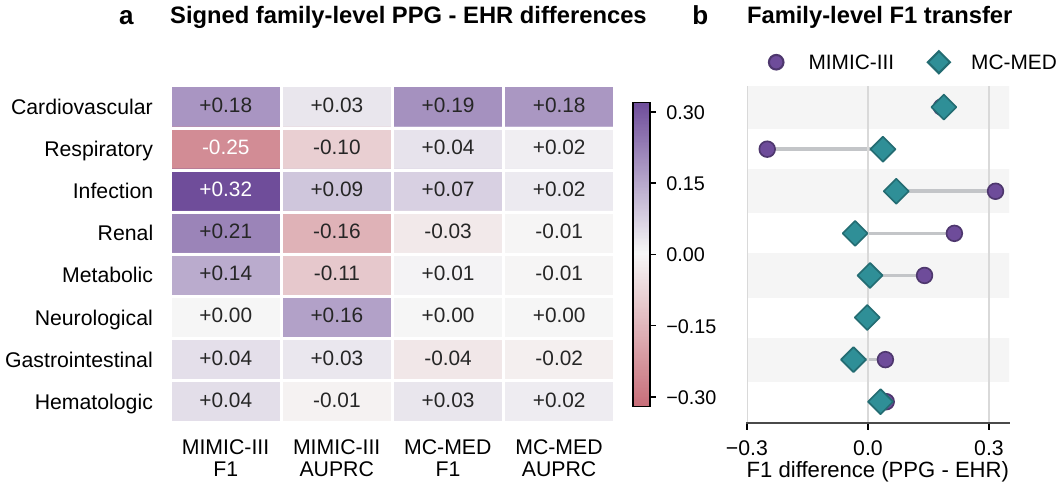}
  \caption{PPG--EHR differences by family for chronic/status labels under
  the same taxonomy of eight families as the acute tasks. Positive values
  favor PPG.}
  \Description{Signed F1 and AUPRC differences by family between PPG and
  EHR in MIMIC-III and MC-MED, together with F1 comparisons by family across
  systems.}
  \label{fig:chronic}
\end{figure}

 The 39 chronic/status labels are disjoint from the acute labels and grouped
under the same eight family taxonomy, with brain metastasis assigned to
Neurological according to the affected organ system.
Table~\ref{tab:chronic_family_results} and Figure~\ref{fig:chronic} show that
PPG gains are concentrated in Cardiovascular and Infection, whereas external
performance remains limited for Renal, Neurological, and Gastrointestinal.
Under frozen \mcmed index-diagnosis evaluation, PPG retains positive label level macro
differences in F1 ($+0.066$) and AUPRC ($+0.049$). The evaluation includes
2,132 encounters and 83,148 label and encounter pairs, with a positive rate
of 2.6\% for the recorded index diagnoses.

\begin{table*}[t]
\centering
\caption{Chronic/status performance for 39 labels disjoint from the acute set,
grouped by disease family. Family rows report unweighted means $\pm$ sample SD
across labels within each family; Family macro reports the unweighted mean
$\pm$ sample SD across the eight family means. SD is omitted when $n=1$, and
$\Delta=\mathrm{PPG}-\mathrm{EHR}$.}
\label{tab:chronic_family_results}
\begin{threeparttable}
\footnotesize
\setlength{\tabcolsep}{2.8pt}
\renewcommand{\arraystretch}{1.03}
\begin{tabular*}{\textwidth}{
@{\extracolsep{\fill}}
>{\raggedright\arraybackslash}p{0.255\textwidth}
r
rrr
@{\hspace{7pt}}
rrr
@{}
}
\toprule
\multirow{2}{*}{\textbf{Disease family}}
& \multirow{2}{*}{\textbf{$n$}}
& \multicolumn{3}{c}{\textbf{F1 $\uparrow$}}
& \multicolumn{3}{c}{\textbf{AUPRC $\uparrow$}} \\
\cmidrule(lr){3-5}
\cmidrule(lr){6-8}
& &
\multicolumn{1}{c}{\textbf{EHR}}
& \multicolumn{1}{c}{\textbf{PPG}}
& \multicolumn{1}{c}{\textbf{$\Delta$}}
& \multicolumn{1}{c}{\textbf{EHR}}
& \multicolumn{1}{c}{\textbf{PPG}}
& \multicolumn{1}{c}{\textbf{$\Delta$}} \\
\midrule

\multicolumn{8}{@{}l}{\bfseries MIMIC-III: internal comparison} \\[-1pt]
Cardiovascular \cite{tiwari2020af}
& 9 & \msd{0.537}{0.285} & \bestmsd{0.719}{0.057} & $+0.182$
& \msd{0.681}{0.103} & \bestmsd{0.713}{0.091} & $+0.032$ \\
Respiratory \cite{bendavid2022resp}
& 3 & \bestmsd{0.818}{0.136} & \msd{0.567}{0.492} & $-0.250$
& \bestmsd{0.730}{0.228} & \msd{0.635}{0.368} & $-0.095$ \\
Infection \cite{adams2022trews}
& 10 & \msd{0.322}{0.353} & \bestmsd{0.638}{0.196} & $+0.316$
& \msd{0.704}{0.099} & \bestmsd{0.796}{0.082} & $+0.092$ \\
Renal \cite{tomasev2019aki}
& 1 & $0.133$ & \textbf{0.348} & $+0.214$
& \textbf{0.726} & $0.564$ & $-0.162$ \\
Metabolic \cite{mantena2022hypoglycemia}
& 6 & \msd{0.338}{0.321} & \bestmsd{0.478}{0.373} & $+0.140$
& \bestmsd{0.809}{0.059} & \msd{0.700}{0.166} & $-0.109$ \\
Neurological \cite{li2023brainMetastasis}
& 1 & \textbf{0.750} & \textbf{0.750} & $0.000$
& $0.792$ & \textbf{0.950} & $+0.158$ \\
Gastrointestinal \cite{shung2020ugib}
& 3 & \msd{0.356}{0.396} & \bestmsd{0.399}{0.346} & $+0.043$
& \msd{0.587}{0.364} & \bestmsd{0.616}{0.392} & $+0.029$ \\
Hematologic \cite{zhou2024sic}
& 6 & \msd{0.615}{0.380} & \bestmsd{0.660}{0.187} & $+0.045$
& \bestmsd{0.724}{0.120} & \msd{0.713}{0.108} & $-0.011$ \\
\addlinespace[1.5pt]
\textbf{Family macro}
& NA & \msd{0.484}{0.236} & \bestmsd{0.570}{0.148} & $+0.086$
& \bestmsd{0.719}{0.068} & \msd{0.711}{0.120} & $-0.008$ \\

\midrule
\multicolumn{8}{@{}l}{\bfseries MC-MED: frozen PPG; EHR fitted within the dataset} \\[-1pt]
Cardiovascular \cite{tiwari2020af}
& 9 & \msd{0.095}{0.043} & \bestmsd{0.283}{0.235} & $+0.188$
& \msd{0.039}{0.024} & \bestmsd{0.218}{0.237} & $+0.179$ \\
Respiratory \cite{bendavid2022resp}
& 3 & \msd{0.057}{0.045} & \bestmsd{0.093}{0.070} & $+0.037$
& \msd{0.027}{0.027} & \bestmsd{0.044}{0.042} & $+0.017$ \\
Infection \cite{adams2022trews}
& 10 & \msd{0.079}{0.080} & \bestmsd{0.148}{0.090} & $+0.070$
& \msd{0.039}{0.049} & \bestmsd{0.063}{0.044} & $+0.024$ \\
Renal \cite{tomasev2019aki}
& 1 & \textbf{0.081} & $0.049$ & $-0.032$
& \textbf{0.024} & $0.019$ & $-0.005$ \\
Metabolic \cite{mantena2022hypoglycemia}
& 6 & \msd{0.156}{0.096} & \bestmsd{0.161}{0.084} & $+0.005$
& \bestmsd{0.090}{0.077} & \msd{0.085}{0.078} & $-0.005$ \\
Neurological \cite{li2023brainMetastasis}
& 1 & \textbf{0.030} & $0.027$ & $-0.002$
& \textbf{0.011} & \textbf{0.011} & $0.000$ \\
Gastrointestinal \cite{shung2020ugib}
& 3 & \bestmsd{0.110}{0.115} & \msd{0.075}{0.085} & $-0.036$
& \bestmsd{0.046}{0.060} & \msd{0.027}{0.035} & $-0.019$ \\
Hematologic \cite{zhou2024sic}
& 6 & \msd{0.045}{0.041} & \bestmsd{0.077}{0.067} & $+0.031$
& \msd{0.019}{0.021} & \bestmsd{0.037}{0.049} & $+0.018$ \\
\addlinespace[1.5pt]
\textbf{Family macro}
& NA & \msd{0.082}{0.040} & \bestmsd{0.114}{0.082} & $+0.033$
& \msd{0.037}{0.024} & \bestmsd{0.063}{0.067} & $+0.026$ \\
\bottomrule
\end{tabular*}
\end{threeparttable}
\end{table*}

\subsection{Robustness and Morphological Evidence}
\label{sec:robustness}

\par Full17 outperforms both reduced representations across the two \mimic acute regimes and exceeds the strongest nonmorphological control across all four dataset--regime settings by 0.060, 0.018, 0.091, and 0.005 in macro AUPRC, respectively, as shown in Table~\ref{tab:acute_controls}. The signal quality index (SQI) is also informative for MC-MED prognosis, where the observed AUPRC gap is 0.005.

\par Across the 22 prognosis tasks in the independent MIMIC-III cohort, the combined score achieved a condition-macro AUPRC of 0.835, compared with 0.822 for PPG morphology alone and 0.814 for the bedside-monitor reference alone (Table~\ref{tab:control}).

\begin{table*}[t]
\centering
\caption{Acute representation ablations and nonmorphological controls, with
unweighted mean $\pm$ sample SD across conditions.}
\label{tab:acute_controls}
\begin{threeparttable}
\footnotesize
\setlength{\tabcolsep}{2.8pt}
\renewcommand{\arraystretch}{1.03}
\begin{tabular*}{\textwidth}{
@{\extracolsep{\fill}}
>{\raggedright\arraybackslash}p{0.115\textwidth}
>{\raggedright\arraybackslash}p{0.155\textwidth}
rrrrrr
@{}
}
\toprule

\multicolumn{8}{@{}l}{
\textbf{A. Feature view ablation on MIMIC-III}
} \\[-1pt]

\textbf{Dataset}
& \textbf{Clinical regime}
& \multicolumn{3}{c}{\textbf{F1 $\uparrow$}}
& \multicolumn{3}{c}{\textbf{AUPRC $\uparrow$}} \\
\cmidrule(lr){3-5}
\cmidrule(lr){6-8}
&
& \multicolumn{1}{c}{\textbf{Full17}}
& \multicolumn{1}{c}{\textbf{NoREL10}}
& \multicolumn{1}{c}{\textbf{RawOnly7}}
& \multicolumn{1}{c}{\textbf{Full17}}
& \multicolumn{1}{c}{\textbf{NoREL10}}
& \multicolumn{1}{c}{\textbf{RawOnly7}} \\
\midrule

\multirow{2}{*}{\mimic}
& Acute warning
& \bestmsd{0.817}{0.117}
& \msd{0.650}{0.242}
& \msd{0.671}{0.171}
& \bestmsd{0.836}{0.099}
& \msd{0.759}{0.139}
& \msd{0.753}{0.143} \\

& Acute prognosis
& \bestmsd{0.833}{0.115}
& \msd{0.671}{0.198}
& \msd{0.673}{0.178}
& \bestmsd{0.822}{0.097}
& \msd{0.764}{0.133}
& \msd{0.766}{0.151} \\

\midrule

\multicolumn{8}{@{}l}{
\textbf{B. Nonmorphological controls evaluated by macro AUPRC}
} \\[-1pt]

\textbf{Dataset}
& \textbf{Clinical regime}
& \multicolumn{1}{c}{\textbf{\makecell{Full17\\PPG}}}
& \multicolumn{1}{c}{\textbf{Demographics}}
& \multicolumn{1}{c}{\textbf{SQI only}}
& \multicolumn{1}{c}{\textbf{Prevalence}}
& \multicolumn{1}{c}{\textbf{Permuted}}
& \multicolumn{1}{c}{\textbf{$\Delta_{\mathrm{ctrl}}$}} \\
\midrule

\multirow{2}{*}{\mimic}
& Acute warning
& \bestmsd{0.836}{0.099}
& \msd{0.776}{0.152}
& \msd{0.776}{0.146}
& \msd{0.687}{0.123}
& \msd{0.749}{0.090}
& $+0.060$ \\

& Acute prognosis
& \bestmsd{0.822}{0.097}
& \msd{0.762}{0.150}
& \msd{0.804}{0.158}
& \msd{0.693}{0.130}
& \msd{0.750}{0.109}
& $+0.018$ \\

\addlinespace[1.5pt]

\multirow{2}{*}{\mcmed}
& Acute warning
& \bestmsd{0.715}{0.170}
& \msd{0.618}{0.190}
& \msd{0.624}{0.223}
& \msd{0.553}{0.176}
& \msd{0.610}{0.184}
& $+0.091$ \\

& Acute prognosis
& \bestmsd{0.707}{0.147}
& \msd{0.647}{0.215}
& \msd{0.702}{0.192}
& \msd{0.572}{0.160}
& \msd{0.667}{0.133}
& $+0.005$ \\

\bottomrule
\end{tabular*}
\end{threeparttable}
\end{table*}

\par With fitted models and thresholds fixed, Table~\ref{tab:mcmed_rare_label_sensitivity} summarizes MC-MED labels with at least 10 or 20 positive instances. PPG--EHR differences in AUPRC remain positive across all three regimes. The F1 difference is negative for acute warning and positive for acute prognosis and chronic/status classification.

\begin{table*}[t]
\centering
\caption{MC-MED sensitivity to the minimum positive count. Filtering changes
only macro membership without altering models or thresholds.}
\label{tab:mcmed_rare_label_sensitivity}
\begin{threeparttable}
\footnotesize
\setlength{\tabcolsep}{3.8pt}
\renewcommand{\arraystretch}{1.06}
\begin{tabular*}{\textwidth}{
@{\extracolsep{\fill}}
llr
ccc
ccc
@{}
}
\toprule
\multirow{2}{*}{\textbf{Clinical regime}}
& \multirow{2}{*}{\textbf{Filter}}
& \multirow{2}{*}{\textbf{Retained}}
& \multicolumn{3}{c}{\textbf{F1 $\uparrow$}}
& \multicolumn{3}{c}{\textbf{AUPRC $\uparrow$}} \\
\cmidrule(lr){4-6}
\cmidrule(lr){7-9}
& & & \textbf{EHR} & \textbf{PPG} & \textbf{$\Delta$}
& \textbf{EHR} & \textbf{PPG} & \textbf{$\Delta$} \\
\midrule

\multirow{3}{*}{Acute warning}
& All labels & 24/24
& \bestmsd{0.727}{0.138} & \msd{0.713}{0.205} & $-0.014$
& \msd{0.639}{0.190} & \bestmsd{0.715}{0.170} & $+0.075$ \\
& Positives $\geq 10$ & 14/24
& \bestmsd{0.742}{0.096} & \msd{0.706}{0.202} & $-0.036$
& \msd{0.663}{0.152} & \bestmsd{0.737}{0.145} & $+0.074$ \\
& Positives $\geq 20$ & 11/24
& \bestmsd{0.716}{0.090} & \msd{0.677}{0.221} & $-0.039$
& \msd{0.623}{0.128} & \bestmsd{0.746}{0.163} & $+0.123$ \\

\midrule
\multirow{3}{*}{Acute prognosis}
& All labels & 24/24
& \msd{0.692}{0.239} & \bestmsd{0.760}{0.120} & $+0.068$
& \msd{0.635}{0.169} & \bestmsd{0.707}{0.147} & $+0.072$ \\
& Positives $\geq 10$ & 11/24
& \msd{0.768}{0.103} & \bestmsd{0.776}{0.084} & $+0.008$
& \msd{0.694}{0.140} & \bestmsd{0.702}{0.149} & $+0.008$ \\
& Positives $\geq 20$ & 4/24
& \msd{0.781}{0.022} & \bestmsd{0.799}{0.056} & $+0.018$
& \msd{0.691}{0.069} & \bestmsd{0.768}{0.098} & $+0.077$ \\

\midrule
\multirow{3}{*}{Chronic/status}
& All labels & 39/39
& \msd{0.089}{0.074} & \bestmsd{0.155}{0.149} & $+0.066$
& \msd{0.042}{0.048} & \bestmsd{0.091}{0.137} & $+0.049$ \\
& Positives $\geq 10$ & 34/39
& \msd{0.098}{0.074} & \bestmsd{0.160}{0.152} & $+0.062$
& \msd{0.047}{0.049} & \bestmsd{0.100}{0.145} & $+0.053$ \\
& Positives $\geq 20$ & 23/39
& \msd{0.118}{0.073} & \bestmsd{0.183}{0.162} & $+0.065$
& \msd{0.059}{0.051} & \bestmsd{0.123}{0.163} & $+0.064$ \\

\bottomrule
\end{tabular*}
\end{threeparttable}
\end{table*}

\subsection{Morphological Evidence and Signal Quality}
\label{sec:morphology_evidence}

\par
\begin{figure}[t]
  \centering
  \includegraphics[width=\columnwidth]
  {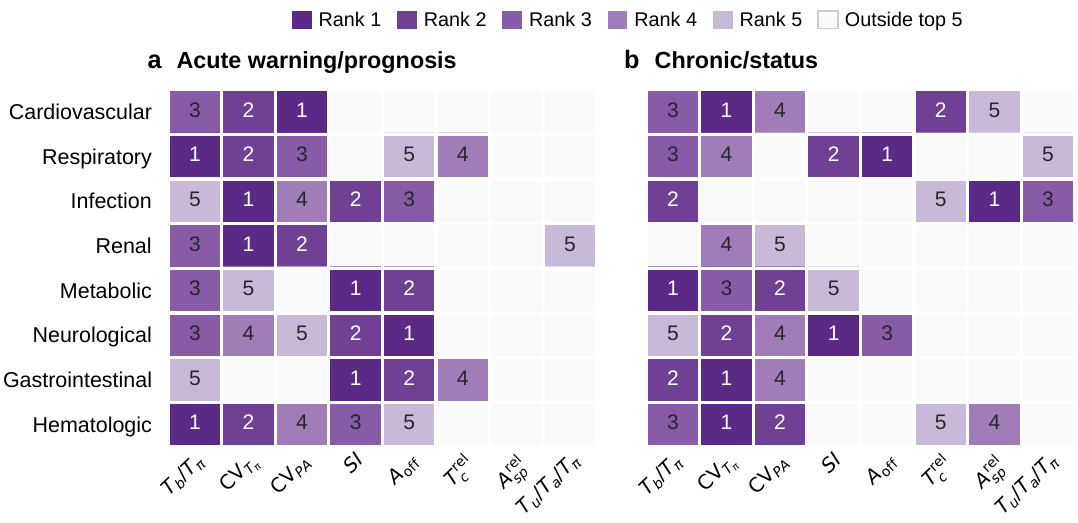}
  \caption{SHAP rank maps by disease family for pooled acute warning/prognosis
  (a) and chronic/status (b). Blank cells indicate descriptors outside the
  top five within each family.}
  \Description{Horizontal SHAP figure showing heatmaps by disease family
  for acute and chronic/status tasks, where cells contain the top five SHAP
  ranks within each family for selected PPG morphology features.}
  \label{fig:shap}
\end{figure}

 Figure~\ref{fig:shap} shows that $T_b/T_{\pi}$, $\mathrm{CV}_{T_{\pi}}$, and $\mathrm{CV}_{\mathrm{PA}}$ repeatedly rank among the five most influential descriptors, whereas the rankings of $\mathrm{SI}$ and $A_{\mathrm{off}}$ vary more substantially across families and regimes. We computed attributions separately for each condition-specific model using GradientExplainer across all three clinical regimes.

\par
\begin{figure}[t]
  \centering
  \includegraphics[width=\columnwidth]
  {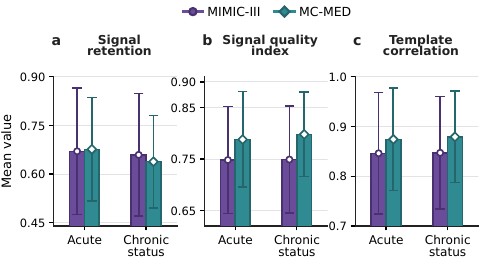}
  \caption{Waveform availability and quality assessment. Points show means, and
  whiskers show one sample SD.}
  \Description{Horizontal figure comparing signal quality through retention,
  SQI, and template correlation across acute and chronic/status task groups in MIMIC-III and MC-MED.}
  \label{fig:quality}
\end{figure}

 Figure~\ref{fig:quality} summarizes waveform retention rates and signal quality across datasets and clinical regimes. The mean retention rate and SQI were, respectively, 67.0 $\pm$ 19.5\% and 0.748 $\pm$ 0.104 for the \mimic acute tasks, 65.9 $\pm$ 18.9\% and 0.749 $\pm$ 0.104 for \mimic chronic/status classification, 67.6 $\pm$ 16.0\% and 0.788 $\pm$ 0.093 for the \mcmed acute tasks, and 63.8 $\pm$ 14.2\% and 0.798 $\pm$ 0.082 for \mcmed chronic/status classification. Despite variation in waveform retention, SQI values were broadly comparable across settings.

\section{Discussion}
\label{sec:discussion}

\par Pulse morphology and routine bedside measurements provided complementary prognostic information in MIMIC-III: their combined score ranked subsequent unfavorable outcomes better on average than either score alone. The chronic/status tasks address a different question. In MC-MED, for example, they distinguish recorded index diagnoses rather than predict subsequent outcomes.

\par The recurring prominence of $T_b/T_{\pi}$, $\mathrm{CV}_{T_{\pi}}$ and $\mathrm{CV}_{\mathrm{PA}}$ points to complementary aspects of pulse shape and rhythm: relative timing within a beat, PPG-derived pulse-interval variability and pulse-amplitude variability. These descriptors summarize individual beats and short sequences, linking predictions to interpretable properties of the recorded waveform.

\par Attribution patterns show how these properties contribute differently across targets. For example, $\mathrm{SI}$ and $A_{\mathrm{off}}$ rank highly in acute digestive/hepatobiliary and neurological tasks and in metabolic/electrolyte prognosis. Relative channels also rank among the leading chronic/status features in several families. They express deviations from the median of the first ten admissible beats in the same recording and, together with ten-beat variability summaries, characterize local waveform dynamics. Full17 thus supplies a common set of physiological descriptors, while each condition retains its own model weights and thresholds.

\section{Conclusion}

\par We investigated whether routinely acquired PPG morphology can serve as a reusable clinical measurement beyond conventional cardiopulmonary applications. Across three regimes, 63 conditions, eight disease families, and two healthcare systems, a fixed 17-channel morphology space supported condition-specific prediction, while frozen external evaluation showed more consistent transfer of ranking than source-selected thresholds. Disjoint label sets, morphology ablations, and quality controls support this cross-disease assessment, with performance varying by family. The reusable component is the physiological representation, with condition-specific models and thresholds. Routine PPG may therefore provide a complementary, continuously available view of systemic physiological state, but its clinical utility requires prospective, device- and population-aware validation.

\newpage 
\section{Acknowledgment}
\par This work was supported by the National Natural Science Foundation of China (Grant No. 32541017), the Opening Foundation of the State Key Laboratory of Transvascular Implantation Devices (Grant No. SKLTID2025102), the Fundamental Research Funds for the Central Universities (Grant No. N22025028), and the Jiangsu Funding Program for Excellent Postdoctoral Talent.

\section{Generative AI Usage}

\par Generative AI tools were used for deterministic clinical-text
extraction and ancillary manuscript-preparation support. DeepSeek-V3-250324 was applied at temperature 0 with fixed schemas to extract clinically supported event times when structured timestamps were unavailable and to resolve prognosis labels not determined by structured rules. GenAI tools also assisted with translation, language editing, and code debugging. The authors defined the research questions, task formulations, extraction schemas, exclusion rules, experimental procedures, and analyses, reviewed the resulting workflow, and retain responsibility for all reported results and interpretations.

\section{Limitations and Ethical Considerations}
\label{sec:appendix_ethics}

\par This retrospective study characterizes associations between PPG morphology and coded conditions. Physiological validation is needed to establish causal or disease-specific mechanisms for feature-level interpretations, including \(T_{\mathrm{sp}}\). Both datasets represent monitored hospital populations, and performance may vary across sensors, care settings, motion levels, and perfusion states. External threshold performance is task dependent, and MC-MED chronic/status evaluation uses recorded index diagnoses with unascertained comorbidity status for nonindex labels.

\par All records are de-identified and analyzed under the data governance requirements of the source datasets. Automated extraction is used only for target construction under fixed settings, ambiguity exclusion, and stratified human review; LLM-generated text and embeddings are excluded from model inputs. Restricted clinical text, patient-level predictions, and potentially identifying intermediate artifacts are not redistributed. The framework is intended for retrospective research rather than autonomous clinical use, which would require prospective validation, calibration, subgroup evaluation, regulatory review, and site-specific oversight.

\FloatBarrier
\clearpage


\clearpage
\appendix
\section{Waveforms and clinical targets}

\begin{table*}[b]
\caption{Pulse and bedside-monitor comparisons in the independent MIMIC-III cohort. Each task receives equal weight within its regime. PRV is derived from pulse intervals.}
\label{tab:control}
\centering
\begin{tabular*}{\textwidth}{@{\extracolsep{\fill}}lrrrrrr@{}}
\toprule
 & \multicolumn{3}{c}{Chronic/status (38 tasks)} & \multicolumn{3}{c}{Prognosis (22 tasks)}\\
\cmidrule(lr){2-4}\cmidrule(l){5-7}
Input & AUPRC & AUROC & F1 & AUPRC & AUROC & F1\\
\midrule
Heart rate & 0.643 & 0.619 & 0.534 & 0.758 & 0.651 & 0.791\\
Heart rate + PRV & 0.672 & 0.662 & 0.562 & 0.784 & 0.699 & 0.809\\
SpO$_2$ & 0.624 & 0.605 & 0.515 & 0.752 & 0.634 & 0.782\\
HR, PULSE and SpO$_2$ & 0.694 & 0.697 & 0.583 & 0.806 & 0.751 & 0.821\\
Three monitors + age and sex & 0.707 & 0.732 & 0.593 & 0.814 & 0.769 & 0.821\\
Full17 & 0.721 & 0.746 & 0.607 & 0.822 & 0.779 & 0.833\\
Full17 + structured score & 0.734 & 0.758 & 0.621 & 0.835 & 0.792 & 0.844\\
\bottomrule
\end{tabular*}
\end{table*}

\paragraph{Pulse measurement.}
Both datasets sampled the plethysmogram at 125\,Hz. The \mimic pipeline used a fourth-order 0.5--5\,Hz bandpass and pyPPG fiducials.
The first and second derivatives describe pulse slope and curvature. Relative channels use the median of the first ten admissible beats as their reference. The 500 sequence positions index beat order, not elapsed time.
The released AdamW configurations specify weight decay $10^{-4}$. Acute settings are learning rate $10^{-3}$, batch size 32, up to 200 epochs, patience 20 and default seed 42. Chronic/status models use batches of 64, up to 18 epochs and patience four, crossing learning rates $\{10^{-3},3\times10^{-4}\}$, dropout $\{0.1,0.3\}$ and seeds $\{42,2026\}$.

\paragraph{Outcome assignment.}
Structured records supplied event times and discharge outcomes. When these were insufficient, DeepSeek-V3-250324 (temperature 0, hosted by PARATERA under institutional approval) returned a time or label, supporting evidence, source and review flag. Unresolved or flagged cases and refusals were excluded. Across tasks, 1,908 MIMIC-III and 3,442 MC-MED encounters underwent extraction, counting each encounter once. Of 3,190 final MIMIC-III prognosis targets, 1,050 (32.92\%) retained model assignments and 168 (5.27\%) differed from the initial structured label. Performance after excluding model-assigned targets was not estimated.
Acute screening excluded two MIMIC-III and 38 MC-MED condition--encounter pairs with missing event times, intermediate outcomes or surrogate timestamps.

Two independent medical-AI experts, blinded to predictions and results, reviewed 440 records stratified by dataset, condition and class. They agreed on the label, evidence, timing and eligibility for 114/125 warning, 114/122 prognosis and 172/193 chronic/status records. Cohen's $\kappa$ was 0.790, 0.845 and 0.740 before exclusion of the 11, 8 and 21 disagreements.
In MC-MED, 2,602 of 81,016 nonindex pairs (3.21\%) had a prior diagnosis with the same code. A prediction for a comorbidity can count as a false positive when the target is the recorded index diagnosis.

\section{Comparators and transfer}

\paragraph{Electronic records.}
MIMIC-III candidate fields comprised admission type and diagnosis, candidate basis, matched and source ICD-9 codes, and ICD chapter. Chronic/status used the PPG patient partitions and training-set one-hot encoding with a missing category. Validation F1, then AUPRC and specificity, ranked logistic regression, random forest, XGBoost and multilayer perceptron candidates.
MC-MED used age, gender, race, ethnicity, arrival hour, weekend arrival and rooming delay. Acute tasks added chief complaint, diagnosis name, ICD-9, ICD-10, candidate basis and ICD chapter. We compared logistic regression and random forest for acute tasks and used logistic regression for chronic/status. Imputation, scaling and encoding used each training fold. Pooled out-of-fold predictions from row-stratified splits determined the model by AUPRC, then F1, and the threshold by F1, without further calibration.

\paragraph{Pulse and bedside-monitor controls.}
For 22 MIMIC-III prognosis tasks, condition-macro AUPRC was 0.835 for fusion, 0.822 for PPG alone and 0.814 for the structured reference (Table~\ref{tab:control}). All methods shared labels, global patient splits, three-hour windows and test rows. Heart-rate features comprised the mean, median, SD and 10th and 90th percentiles. PRV added block-median SDNN, RMSSD, pNN50 and interbeat-interval IQR. Each monitor contributed its mean, median, SD, minimum, maximum and last reading. Age and sex completed the 20 inputs. Training data determined imputation and scaling. Validation selected logistic regression ($C=0.1,1,10$) or ExtraTrees (minimum leaf size 2, 5 or 10), the fusion weight $\alpha\in\{0,0.25,0.5,0.75,1\}$ in $\alpha p_{\rm PPG}+(1-\alpha)p_{\rm ref}$, and the decision threshold.

A separate comparison over 1,897 MIMIC-III windows gave a Full17 minus extended-SQI AUPRC difference of 0.0423 across 22 prognosis tasks. Extended SQI includes physiological variability. In prespecified subsets, the differences were $-0.0029$ for 25 status tasks and $+0.0022$ for five prognosis tasks (97.5\% paired patient-cluster intervals $[-0.0245,0.0178]$ and $[-0.0739,0.0763]$). The 0.005 gap in MC-MED prognosis (Table~\ref{tab:acute_controls}) is a separate descriptive estimate.

\begin{figure*}[tp]
\centering
\includegraphics[width=.74\textwidth]{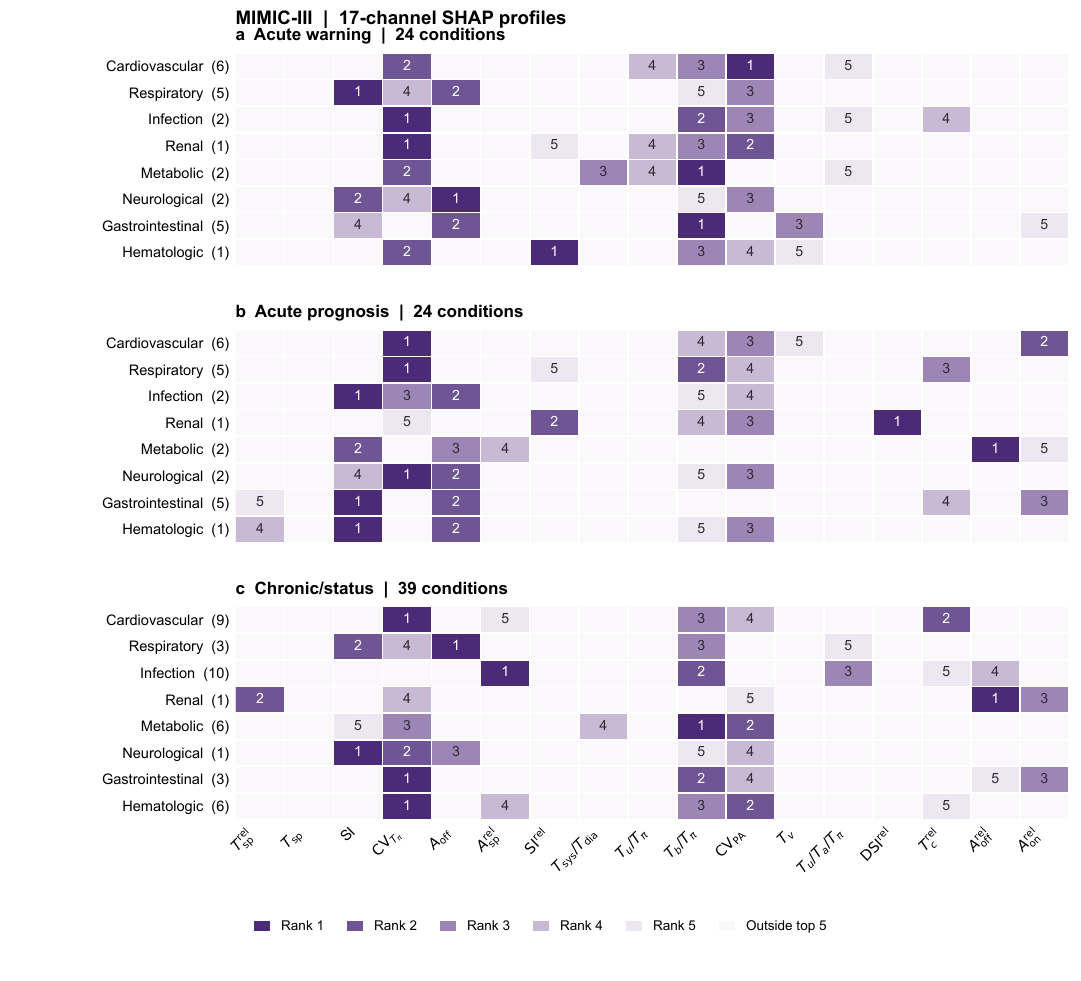}
\caption{MIMIC-III attribution ranks for (a) warning, (b) prognosis and (c) chronic/status. Each row gives the five highest-ranked channels in one clinical family; parentheses give the condition count.}
\Description{Three heatmaps give the five highest ranks among 17 pulse descriptors for each of eight clinical families. Cardiovascular warning ranks pulse-amplitude variability first; prognosis and chronic/status rank pulse-interval variability first.}
\label{fig:regimeprofiles}
\end{figure*}

\section{Variation across diagnoses and patients}

\paragraph{Diagnostic overlap.}
The 63 labels cover 55 ICD codes and 87 condition--task combinations. Within each label set, shared categories in AHRQ's Clinical Classifications Software Refined (CCSR, v2026.1) connected labels into 14 acute and 24 chronic/status groups; three-character ICD codes yielded 14 and 28. Table~\ref{tab:groups} compares the condition mean with the lowest group-macro difference, obtained by averaging the smallest paired difference in each group. All four acute lower bounds were positive. The MIMIC-III chronic/status lower bound changed sign with the grouping rule.

\begin{table}[t]
\caption{PPG--EHR differences by dataset and task, with lower bounds for group-macro $\Delta$AUPRC. For acute \mbox{MIMIC-III} tasks, rounding uncertainty in the bounds is at most 0.001.}
\label{tab:groups}
\centering
\setlength{\tabcolsep}{2.8pt}
\renewcommand{\arraystretch}{1.03}
\begin{tabular*}{\columnwidth}{@{\extracolsep{\fill}}>{\hspace{0.55em}}lcccc@{}}
\toprule
 & \multicolumn{2}{c}{\textbf{Condition mean}}
 & \multicolumn{2}{c@{}}{\textbf{Group lower bound}}\\
\cmidrule(lr){2-3}\cmidrule(l){4-5}
\multicolumn{1}{@{}l}{\textbf{Task}}
 & \textbf{$\boldsymbol{\Delta}$AUPRC}
 & \textbf{$\boldsymbol{\Delta}$F1} & \textbf{CCSR} & \textbf{ICD}\\
\midrule
\multicolumn{5}{@{}l}{\textbf{MIMIC-III}}\\
Warning   & $+0.1149$ & $+0.0188$ & $+0.0990$ & $+0.0990$\\
Prognosis & $+0.0916$ & $+0.0223$ & $+0.1050$ & $+0.1050$\\
Status    & $+0.0075$ & $+0.1410$ & $+0.0153$ & $-0.0047$\\
\addlinespace[2pt]
\multicolumn{5}{@{}l}{\textbf{MC-MED}}\\
Warning   & $+0.0752$ & $-0.0139$ & $+0.0542$ & $+0.0542$\\
Prognosis & $+0.0719$ & $+0.0678$ & $+0.0337$ & $+0.0337$\\
Index retrieval & $+0.0492$ & $+0.0660$ & $+0.0158$ & $+0.0288$\\
\bottomrule
\end{tabular*}
\end{table}

MIMIC-III tasks with identical test patient--encounter--target sets formed 22 warning, 18 prognosis and 34 chronic/status groups. At least one test patient appeared in both conditions in 69/276 warning, 77/276 prognosis and 182/741 chronic/status condition pairs.

\paragraph{Patient-level uncertainty.}
Five MIMIC-III prognosis tasks with at least ten positive and ten negative test patients each covered 212 patients and 364 records. In 5,000 bootstrap draws from the full 255-patient pool, each patient had the same weight across tasks; scores and thresholds stayed fixed. All draws were valid.

Condition-macro AUPRC was 0.7773 (95\% percentile CI 0.7075--0.8556) and F1 was 0.7116 (0.6467--0.7686). These intervals describe patient sampling; the main tables report SD across conditions or families.

\paragraph{Attribution by task.}
We used SHAP GradientExplainer on acute checkpoints and on chronic/status models refitted with the selected configurations. For each model, we explained positive-class probabilities using four training examples as background and two positive test examples (one for three chronic/status models).

Figure~\ref{fig:regimeprofiles} gives the rankings for each task. Absolute attributions were averaged over sequence positions and examples within a condition and then over conditions within a family.

For cardiovascular conditions, pulse-amplitude variability ranked first for warning, whereas pulse-interval variability ranked first for prognosis and chronic/status. The normalized timing of the APG $b$ landmark ranked third, fourth and third, respectively.

\end{document}